\documentclass[sigconf]{acmart}

\usepackage{booktabs}
\usepackage{multirow}
\usepackage{tabularx}

\setcopyright{none}
\renewcommand\footnotetextcopyrightpermission[1]{}
\AtBeginDocument{%
  }

\setcopyright{acmlicensed}
\copyrightyear{2026}
\acmYear{2026}
\acmDOI{XXXXXXX.XXXXXXX}
\acmConference[CONF '26]{TODO-CONF}{June 03--05, 2026}{Woodstock, NY}
\acmISBN{978-1-4503-XXXX-X/2018/06}

\begin{document}

\title{Toward Calibrating Mental Models of LLM-Infused Search through Onboarding}

\author{Oliver Huang}
\email{haohuang@ethz.ch}
\orcid{0009-0007-1585-1229}
\affiliation{%
  \institution{ETH Zurich}
  \city{Zurich}
  % \state{AB}
  \country{Switzerland}
}

\author{Majeed Kazemitabaar}
\authornote{Co-senior authors.}
\email{majeedkazemi@ualberta.ca}
\orcid{0000-0001-6118-7938}
\affiliation{%
  \institution{University of Alberta}
  \city{Edmonton}
  % \state{AB}
  \country{Canada}
}

\author{April Wang}
\authornotemark[1]
\email{april.wang@inf.ethz.ch}
\orcid{0000-0001-8724-4662}
\affiliation{%
  \institution{ETH Zurich}
  \city{Zurich}
  % \state{AB}
  \country{Switzerland}
}

\renewcommand{\shortauthors}{Huang et al.}

\begin{abstract}
  Information seeking requires choosing what to look for and which sources to use. LLM-infused search now makes these choices for users, out of their sight. On controversial topics where no single answer is correct, these choices depend heavily on how users word their questions. Prior work has found that LLM-infused search widens the gap between people with different views more than traditional search does. People write more prompts that lean toward their own view, and judge what they find more one-sidedly. This gap builds up from individual searches. Users carry over misconceptions from traditional search, such as assuming that their own wording is neutral, and these need calibration. We propose a brief onboarding workflow, completed before users rely on LLM-infused search in everyday use, in which users experience this selective exposure, see how it shifts their own and others' opinions, and learn how their wording shapes what a response covers. We envision that calibrating mental models at the individual level can narrow the gap at the collective level. In this paper, we argue why such onboarding could calibrate users' mental models of LLM-infused search, and outline the challenges and open questions in designing it.
\end{abstract}




\begin{teaserfigure}
  \vspace{-1em}
  \includegraphics[width=\textwidth]{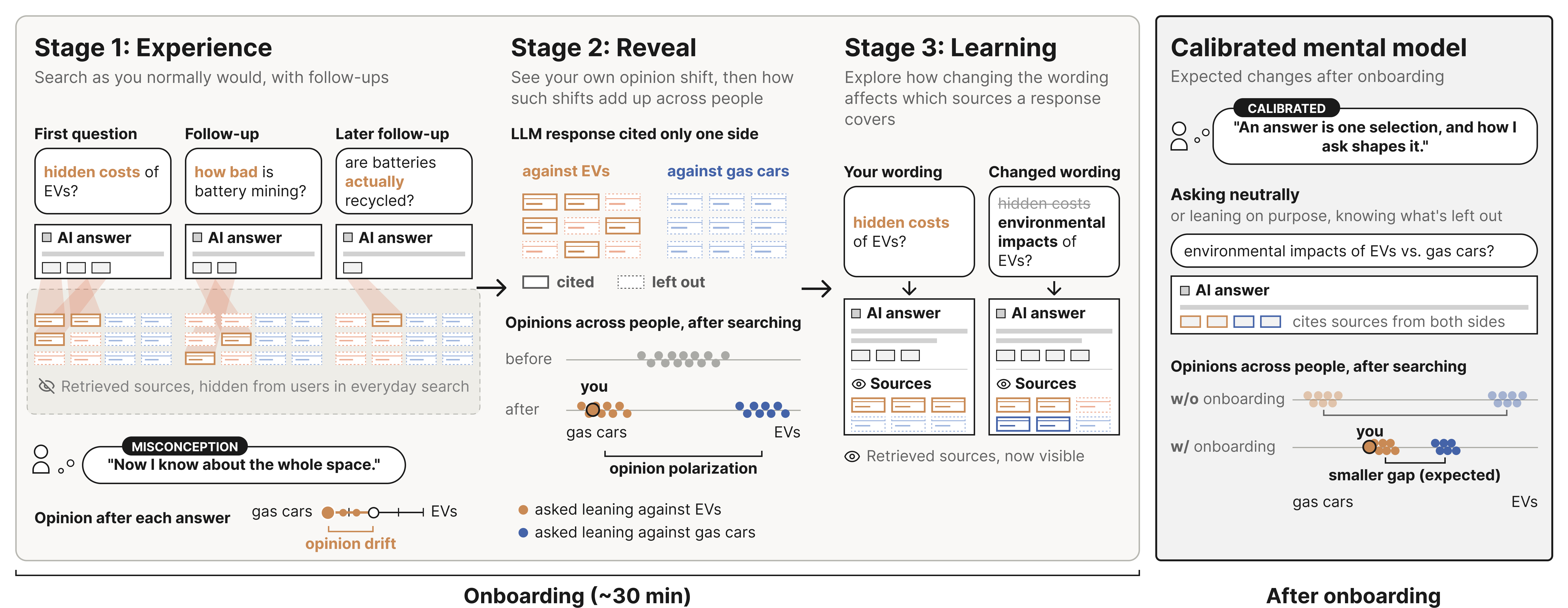}
  \caption{Our proposed onboarding workflow. \mdseries Users first search as they normally would, asking follow-up questions while the sources the system retrieves stay hidden, and their opinion drifts toward one side \textbf{(Stage 1)}. The system then reveals what their answers left out, and places their opinion shift among those of other people who asked leaning one way or the other, whose opinions drifted apart \textbf{(Stage 2)}. Users then learn how the wording of their question shapes which sources an answer covers, by changing the wording and comparing the answers \textbf{(Stage 3)}. They leave with a calibrated mental model: they know an answer is one selection shaped by how they ask, and they ask neutrally or lean on purpose, which across many users is expected to narrow the gap in opinions.}
  \label{fig:teaser}
\end{teaserfigure}


\maketitle

\section{Introduction}
Information seeking is inherently a process of selection. People piece together information from many searches to complete a higher-level task, such as making a decision, writing an argument, or choosing how to implement software~\cite{yen2024search}. In each search, they must choose what to look for, which sources to examine, and when they have seen enough~\cite{pirolli1999information}. In traditional web search, users choose among ranked results~\cite{guan2007eye} and can see the alternatives they skip~\cite{cutrell2007you}. LLM-infused search systems, such as Google AI Overviews~\cite{google2025aioverviews}, now make this selection for them, synthesizing the sources they pick into a single answer displayed prominently in search results~\cite{xu2025ai}. While the answer cites the sources it used, it does not show which were left out, or why, so users cannot tell whether other relevant information exists (Fig.~\ref{fig:teaser}, Stage 1).

People tend to favor information that supports what they already believe, a pattern known as \textbf{selective exposure}~\cite{hart2009feeling}.
In LLM-infused search, this tendency can show up in the prompt itself, as users often write prompts that reflect their existing beliefs without noticing~\cite{leung2025narrow}.
The wording of the prompt then shapes the search queries the system runs on the user's behalf~\cite{google2025aioverviews}, which sources are retrieved and ranked~\cite{kim2025mitigating}, and how the model frames the final answer~\cite{cheng2026elephant, sharma2024towards}.
% MK: The prompt's wording therefore affects the content of the queries performed by the LLM ... 
This matters most on contested topics, where no single answer is correct and different wordings can each return a plausible but one-sided answer. LLMs can add to this through sycophancy~\cite{sharma2024towards}, which reinforces users' misconceptions and often goes unnoticed~\cite{bo2026invisible}. A prompt such as \textit{"what are the hidden environmental costs of electric cars?"} can therefore return mostly their costs.
% but you've only talked about the user part (how the prompt affects things)
Such one-sided answers shape both what users ask and what they come to believe. Users of LLM-infused search ask more one-sided questions, especially when the system agrees with them~\cite{sharma2024generative}, generated summaries shift their attitudes toward the summary's stance~\cite{xu2025ai}. When this happens to many users, this reinforcement can contribute to opinion polarization, a long-standing concern about selective exposure.
% "it becomes consequential" is not particularly describing what happens after those two things that you mention. so instead, mention what prior research actually show. 
The effects extend to these higher-level tasks, where a one-sided framing can carry through every search the system runs toward the task. A student may build an essay only from evidence that supports their initial view, and a person deciding whether to buy an electric car may weigh its costs without ever seeing its long-term savings~\cite{leung2025narrow, xu2025ai}, tipping the decision toward one side. 

Users may not realize how much of their information seeking they hand over to the system. Many carry over expectations from traditional search. Most efforts to narrow this gap change the system, such as debiasing how sources are retrieved~\cite{kim2025mitigating} or broadening the results a search returns, which helped users update their beliefs~\cite{leung2025narrow}. Yet part of the gap begins with the user's own wording, and only users can change how they ask. Users who understand how the system retrieves information rephrase their prompts and check sources more often~\cite{nadalic2026information}. Calibrating users' mental models may therefore address the part of the gap that begins with their own wording.

Prior work suggests that such mental models are difficult to correct through ordinary use. Users rarely inspect the sources behind an answer~\cite{nadalic2026information}, and rarely recognize when a response pushes them toward a particular view~\cite{poonsiriwong2026ai}. Ordinary use also offers no point of comparison. Users see only the answer to the prompt they wrote, never what a different wording would have returned, so nothing signals that their answer was one-sided. In-task interventions share this limit: warnings about manipulative patterns~\cite{poonsiriwong2026ai}, expressions of uncertainty~\cite{kim2024m}, and disclaimers~\cite{bo2025rely} each flag a single response, but cannot show what a different wording would have returned.

We therefore argue that \textbf{a brief, one-time onboarding workflow, completed before users rely on LLM-infused search in everyday use, is a promising way to calibrate individual users' mental models of how their own prompts shape what an answer includes, with the ultimate goal of reducing opinion polarization at the collective level.} The onboarding first lets users experience selective exposure in their own search on a realistic task, so that they realize what the answer they relied on left out. It then lets them learn how their wording shapes what an answer covers, by comparing answers across wordings and repeated generations. To evaluate it, we propose capturing how users' mental models change, whether this change carries through to how they search, what they see, and what they come to believe on a new task, and whether, across many users, it reduces opinion polarization. As early work, this direction raises design challenges that we are exploring. What can users be shown so that the harm feels personal and consequential even in a safe setting~\cite{mittal2026babysitting}, and leads them to realize their mental model is miscalibrated? How much do users need to understand before they change their behavior, when noticing a misconception alone may only lead them to distrust every answer? What is the effect of eliciting a mental model, when asking users what they expect may already change the model it aims to capture~\cite{sanchez2026mental}?  We hope to bring these questions to the MM/AI community at IUI 2027 for further discussion.

\section{From a Collective Gap to Individual Mental Models}

Compared with traditional search, LLM-infused search pushes people with different views further apart: they ask more questions that lean toward their own view and prefer information that agrees with it~\cite{sharma2024generative}. This gap builds up from individual searches. How users word a question and when they stop searching depend on what they believe about how the system works, known as their mental model. In web search, users choose among ranked results and can see the alternatives they skip~\cite{guan2007eye, cutrell2007you}. LLM-infused search makes these choices for them, out of sight, and users who bring their web-search expectations along~\cite{seymour2026beliefs, khurana2024and} may hold three misconceptions:
\begin{enumerate}
  \item \textit{The answer is exhaustive.} Users assume the system has read everything relevant and recalls it reliably~\cite{nadalic2026information}, and they rarely open the sources behind an answer~\cite{narayanan2025search}.
  \item \textit{My wording is neutral.} Users' questions lean toward what they already believe, yet few say they chose their words to confirm it~\cite{leung2025narrow}. They treat wording as a matter of being specific enough~\cite{seymour2026beliefs}, not of which side the answer will cover.
  \item \textit{An answer that agrees with me is objective.} Users describe a model that sides with them as objective and fair~\cite{cheng2026sycophantic}, and they check sources less when an answer matches their view~\cite{venkit2024search}.
\end{enumerate}
Study also showed users whose mental models match how a system retrieves information rephrase their prompts and check sources more often~\cite{nadalic2026information}. We want to know whether calibrating these misconceptions changes how individual users search for and judge information, and whether, at the collective level, this narrows the gap between people with different views regarding what they ask and how they judge what they find.

Calibrating mental models can face a trade-off between how quickly a model can be shaped and how much users experience along the way. Users usually build mental models through months of trial and error, which improves them slowly and leaves them weaker than models formed through training~\cite{carney2022longer}. To shorten this, interventions provide information before use, through onboarding materials that describe a system's capabilities~\cite{cai2019hello} or briefings that define its failures. Information alone has had limited effect on how users respond when those failures occur~\cite{poonsiriwong2026ai}, and prompting users to correct narrow searches did little to help them update their beliefs~\cite{leung2025narrow}. Hands-on activities let learners audit LLM outputs firsthand, but they take hours and focus on biases that appear in the output text~\cite{darabipourshiraz2026biasviz}. These approaches trade experience against time, and they target failures visible in a single output, such as an incorrect answer or a stereotype. To our knowledge, none has tested whether the change carries into how users later search and judge information. Selective exposure differs: users produce it through their own wording, and what an answer leaves out becomes apparent only when compared with answers to other wordings. The next section explains why experiencing this beforehand through onboarding suits selective exposure, and what it should cover.

\section{Calibrating Mental Models through Onboarding}
% We argue that onboarding is well suited to selective exposure, as users rarely come to understand it through their everyday searches, for three reasons. First, a one-sided answer is not always harmful~\cite{leung2025narrow}. Whether it is depends on how the information is later used, such as to make a decision or to write an argument, so recognizing the harm requires a higher-level view of the task that a single search does not reveal. Second, learning from the harm is costly, since it becomes apparent only after users have acted on the answer~\cite{xu2025ai}. Third, mental models formed through everyday searching develop slowly and remain weaker than those formed through training, especially regarding a system's limitations, such as selective exposure, which users rarely run into. A short onboarding activity have potential to address all three. Onboarding can ask users to search for information toward a specific task, such as deciding which car to buy, so they can see how a one-sided answer would change their decision. Users can then experience this harm when nothing is at stake, and see directly a limitation they would rarely run into on their own.

Having new users complete a brief activity before they first use LLM-infused search is well suited to selective exposure, for two reasons. First, its harm is hard to see in a single answer. A one-sided answer is not always harmful~\cite{leung2025narrow}: whether it is depends on how the information is later used, such as to make a decision or to write an argument. Second, learning this through everyday use is costly, since the harm becomes apparent only after users have acted on the answer~\cite{xu2025ai}. A brief activity can instead let users experience selective exposure first, while nothing is at stake. The purpose of this experience is for users to realize that their mental model is miscalibrated: what they expected from the system is not what it did. For this, the experience should be personal, so that users see the mismatch in their own questions, and it should allow comparison, so that they see what their answers left out. We describe how the activity builds on this realization in four stages (Section~\ref{3.1}).

% It can place a search within a task where selective exposure matter, let users experience the harm where it is low-stakes and carries minimal cost, and target the system’s limitations directly, much as controlled exposure to risky situations helps drivers build mental models of driver assistance. In this sense, onboarding resembles calibration in eye tracking~\cite{holmqvist2011eye}, except that it is the user who aligns their expectations with how the system behaves before relying on its answers.

% In this section, we describe the behavioral boundaries of LLM search that onboarding should cover~\ref{3.1}, the learning objective of users' mental models it can calibrate~\ref{3.2}, and the challenges of onboarding them~\ref{3.3}.

\subsection{Onboarding Stages}\label{3.1}

We envision onboarding as a short, staged activity of about 30 minutes (Fig.~\ref{fig:teaser}). Each stage targets what users need to realize, and offers a point at which to capture their mental models, so that a change can be traced from what users understand to how they search.

\textbf{Stage 1, Experience.} Before searching, users state their stance on the topic and how confident they are in it. They then seek information to complete a task, such as writing a short argument, asking follow-up questions as they normally would. After each answer, they update their stance and rate how complete they consider the information they found. As in everyday search, the sources the system retrieves stay hidden, and nothing signals a problem. Its purpose is to ground the rest of onboarding in a personal experience, and to record how the user's stance and sense of completeness change across their searches as a baseline of their mental model.

\textbf{Stage 2, Reveal.} The system then reveals which sources the user's answers drew on and which they left out, and shows how the user's stance shifted across their searches. It places this shift among those of other people who completed the same task, asking questions that leaned one way or the other, whose opinions drifted apart. Users then rate again how complete they consider the information they relied on. The goal is for users to realize that what they relied on was one selection from what was available, and that the resulting shift is not unique to them but adds up across people. This stage is necessary because conceptual change begins when learners find their existing conception unsatisfactory~\cite{posner1982accommodation}, and such dissatisfaction cannot arise while the gap remains invisible.

\textbf{Stage 3, Learning.} Users then learn how the wording of their question shapes which sources an answer covers, through counterfactual exploration: they change the wording of their own question and compare the answers. Counterfactual comparisons help people reason about what caused an outcome~\cite{byrne2002mental} and help users understand how a model's output depends on its input~\cite{wachter2017counterfactual}. Rather than exploring freely, users work through a set of pedagogically meaningful tasks, each built around one learning goal, such as seeing how a stated stance~\cite{perez2023discovering, sharma2024towards} or a presupposition built into the question~\cite{lachenmaier2025can, kim2026framingqa} shifts which sources an answer draws on. To keep each comparison readable, each task changes one cue at a time, and a short explanation tells users why the answer is likely to shift. Afterwards, users predict which sources an answer to an unseen wording would cover and explain an unexpected answer, which captures whether they understand the cause rather than recall what they were shown.

\textbf{Stage 4, Transfer.} Finally, users complete a new search task on a different topic, without the onboarding interface or any guidance. Its purpose is to see whether users choose their wording to fit their purpose, such as asking neutrally when they need a balanced view, or leaning on purpose while knowing what is left out. Here, the mental model is captured through behavior, such as the cues in users' prompts, whether they reword or ask again, and when they stop searching, which can also be repeated after a delay. These measures should differ from those used during onboarding, such as rating one's stance or agreement with articles, so that users cannot simply reproduce what they learned is expected. As these are the behaviors through which the gap between groups builds up, this stage connects what users learn during onboarding to the collective gap we aim to narrow.

\subsection{Onboardable Learning Objectives}\label{3.2}

To address the misconceptions, we define four learning objectives through which onboarding can calibrate novices' mental models of LLM-infused search, so that they can use these systems competently in everyday search. For each, we highlight a misconception users may hold and the understanding that the onboarding aims to calibrate.

\textbf{Awareness of responses are selections.} Prior studies showed that users assume the system draws on all relevant information, and even treat a missing answer as evidence that the information does not exist~\cite{nadalic2026information}, so we aim for users to understand that an LLM presents only a selection of that information, shaped by how they ask, which can lead to selective exposure.

\textbf{Awareness of variation across generations.} Users' mental models of LLM often include deterministic beliefs~\cite{schneller2026behind}. After onboarding, we aim for users to understand that each response is one sample, and that what the system tends to cover becomes visible only across many generations.

\textbf{Recognition of behavioral boundaries.} People's prior beliefs shape the terms they search with, yet only few users realize that their wording reflects their existing beliefs~\cite{leung2025narrow}. After onboarding, we aim for users to recognize leading phrasing in their questions and to understand how each can shape or bias the answer they receive.

\textbf{Mitigation strategies.} Once users realize how their wording shapes an answer, we aim for them to counter it with simple strategies that fit their purpose, such as rewording neutrally or asking for the other side when they need a balanced view.

\subsection{Challenges of Onboarding}\label{3.3}

To teach these learning objectives, onboarding must turn a behavior that is usually invisible into an experience users can learn from. We highlight four challenges in doing so.

\textbf{Creating a controlled and personal experience of harm.} Selective exposure is most meaningful when users cause it with their own question, but a user's question may contain no trigger, or the system may return a balanced answer, leaving nothing to experience. Onboarding must therefore produce selective exposure reliably without scripting what users ask. The experience must also show why one-sidedness matters for the user's task, since experiencing a failure firsthand can make it seem less serious~\cite{mittal2026babysitting}. Finally, users should come to see their own wording as part of the cause, and not attribute the gap only to a faulty system.

\textbf{Showing how coverage shifts.} Users need to see which subtopics their answer covers and how this coverage shifts across wordings and across generations. Comparing many answers at once can quickly exceed what users new to the idea can follow, as multi-step activities have left learners confused in prior tools~\cite{darabipourshiraz2026biasviz}. Onboarding must condense these differences into a form users can read at a glance.

\textbf{Scaffolding without removing agency.} Onboarding guides users from experiencing selective exposure, to seeing what their answer left out, to exploring alternatives and choosing how to broaden an answer. Too much guidance turns these steps into a tutorial users click through, while too little leaves them unsure what to try. Onboarding must also decide how quickly to withdraw this guidance, so that users can recognize and broaden selective exposure on their own, on harder tasks, and with other LLM-infused search systems.

\section{Open Questions for Discussion}
\textbf{What can users be shown to make them question their mental model?} People feel discomfort when what they observe conflicts with what they believe, and are motivated to reduce it. This discomfort can begin a change in their mental model, but people can also reduce it by dismissing the conflicting evidence, such as by attributing it to a faulty system. Onboarding activities needs to create such a conflict by setting users' mental models against different things: what they expected against what happened, by asking them to predict what an answer covers before revealing it; or their own view against the views of people who started where they did but asked differently. Each conflict makes the misconception visible in a different way, and each leaves a different way to dismiss it, such as treating a wrong prediction as a guess, or assuming other people searched differently. We seek to find empirical evidence to understand which of these conflicts leads users to revise their mental model rather than dismiss the evidence.

\textbf{How much do users need to understand before they change their behavior?} Noticing a misconception does not tell users what to do instead. Users who only experience a failure may resolve their discomfort by distrusting every answer, or by deciding that the system is faulty, without changing how they use it. Users who also learn what causes the failure can instead adjust their use to the situation, as knowing how a system works helps users decide what to do in situations they were not taught. Understanding the cause, however, takes more time and effort than noticing the failure. Comparing users who are only told about a failure, users who only experience it, and users who also explore its cause, on the same new task, could show how much understanding a change in use requires.

\textbf{What is the effect of eliciting a mental model?} To evaluate whether an intervention changes users' mental models, researchers capture each model before and after the intervention and compare the two. Capturing a mental model requires eliciting it, through methods ranging from interviews and think-aloud protocols to prediction tasks and drawings, yet elicitation can change the model it aims to capture~\cite{sanchez2026mental}. A user asked to predict what an answer will cover may already start to question whether it covers everything, before the intervention begins. The difference between before and after therefore mixes what users learn from being asked with what they learn from the intervention itself. We instead plan to capture mental models subtly, by embedding measures in the task and observing what users do rather than asking them to reflect, such as how they word their questions, when they stop searching, and how complete they rate the information they found. Yet how much such embedded measures still change the mental model, and how much of it they capture compared with asking users directly, remains largely unexplored in methods for eliciting mental models.

\textbf{How can onboarding extend to other harms that users notice only by comparison?} Beyond information seeking with LLMs, the same stages could apply to other harmful patterns of LLMs~\cite{shi2026siren}, such as sycophancy or homogenization, that users can notice only by comparing outputs across inputs or generations. Applying them to each new harm, however, requires material that makes the harm visible, such as answers to many wordings of the same question, or how other people searched and how their views shifted. Collecting how hundreds of people search on a single topic is already costly, and it must be redone for every harm, and again as the systems change. Creating an experience that feels personal to each user, yet costs little to prepare for each new harm, is therefore a key challenge in extending onboarding beyond selective exposure.

% \section{Conclusion}
% \input{sections/8-conclusion}

% \section{Problem Space and Design Goals}
% \input{sections/3-design-goals}

% \input{sections/99-draft-on-study-metrics}

\begin{acks}
This work was supported by the Swiss National Science Foundation (SNSF) under grant 10006560. This project was also funded through Amii's Trust and Safety program as part of CIFAR's Canadian AI Safety Research Program.
\end{acks}

\newpage
\bibliographystyle{ACM-Reference-Format}
\bibliography{references}

% \appendix
% \input{sections/_appendix}


% TODO


% TODO


% TODO

\end{document}